\documentclass[11pt]{article}

\usepackage{amsmath,amsthm,amssymb}
\usepackage{booktabs}
\usepackage{enumitem}
\usepackage{fullpage}
\usepackage[colorlinks=true,linkcolor=blue,citecolor=blue,urlcolor=blue]{hyperref}

\setlist{itemsep=2pt,parsep=0pt,topsep=3pt}
\setlist[itemize,1]{label=$\bullet$}

\newtheorem{theorem}{Theorem}
\newtheorem{proposition}{Proposition}
\newtheorem{lemma}{Lemma}
\newtheorem{corollary}{Corollary}
\theoremstyle{definition}
\newtheorem{definition}{Definition}
\theoremstyle{remark}
\newtheorem{remark}{Remark}

\newcommand{\Dhd}{D^{\mathrm{hd}}_a}
\newcommand{\ssent}[1]{\mathtt{s}_{#1}}
\newcommand{\rrecv}[1]{\mathtt{r}_{#1}}
\newcommand{\SR}{\mathrm{SR}}
\newcommand{\RS}{\mathrm{RS}}
\newcommand{\SSpat}{\mathrm{SS}}
\newcommand{\sil}{\mathrm{sil}}
\renewcommand{\le}{\leqslant}\renewcommand{\ge}{\geqslant}

\title{Fooling Sets in Half-Duplex Communication with an Adversary:\\A Linear Separation and an Upper Bound}
\author{Mikhail Dektiarev}
\date{}

\begin{document}
\maketitle

\begin{abstract}
In half-duplex communication with an adversary (Hoover, Impagliazzo, Mihajlin, and Smal, 2018), each player in each round sends a bit or receives, and an adversary supplies the received bits when both listen; its deterministic complexity $\Dhd(f)$ satisfies $\frac{1}{2} D(f) \le \Dhd(f) \le D(f)$ relative to the classical deterministic complexity $D(f)$. We prove two results on fooling sets in this model. First, for every $n \ge 1$, we construct a total Boolean function~$g_n$ on length-$n$ words over $5$-element alphabets with $2n + 1 \le \Dhd(g_n) \le 2n + 2$ and a $1$-fooling set of size~$5^n$, so both $\Dhd(g_n)/D(g_n)$ and $\Dhd(g_n)/N^1(g_n)$ (where $N^1$ is $1$-nondeterministic complexity) converge to $2/\log_2 5 < 0.8614$ (improving the asymptotic ratio $4/\log_2 17 \approx 0.9786$ of Kuptsov, arXiv:2612.08850); in particular, fooling sets can exceed $2^{\Dhd(f)}$. Encoding inputs in binary yields $h_m : \{0, 1\}^m \times \{0, 1\}^m \to \{0, 1\}$ ($m \ge 3$) with $D(h_m) \ge m - 2$ and $\Dhd(h_m) \le (2/\log_2 5)m + 2$, answering Open Problem~3 of Hoover et al. Second, every fooling set~$F$ of any function~$f$ with $d = \Dhd(f)$ satisfies $|F| \le (29/12)^d$, improving the base $5/2$ from Hoover et al.'s double-covering argument (and improving Kuptsov's bound $\frac{4}{5}(5/2)^d$ for $d \ge 7$); hence the smallest base~$c$ with $|F| \le c^{\Dhd(f)}$ lies in $[\sqrt{5}, 29/12]$.
\end{abstract}

\section{Introduction, Model, and Main Results}\label{sec:intro}

In Yao's classical model~\cite{yao,kn}, Alice (holding $x \in X$) and Bob (holding $y \in Y$) compute $f : X \times Y \to Z$ on finite nonempty sets $X, Y$ by exchanging bits sequentially. In each step, the transcript so far determines which player speaks, and that player sends a bit determined by their input and the transcript so far. The protocol terminates once the transcript determines $f(x, y)$ (so both players output $f(x, y)$), and $D(f)$ is the minimum worst-case number of bits exchanged. A \emph{monochromatic rectangle} for~$f$ is a product set $X' \times Y' \subseteq X \times Y$ on which $f$ is constant. The \emph{fractional monochromatic covering number} $\mathrm{Cov}_{\mathrm{frac}}(f)$~\cite{kkn95} is the minimum total weight $\sum_R w_R$ of nonnegative weights $w_R$ on monochromatic rectangles~$R$ with $\sum_{R \ni (x, y)} w_R \ge 1$ for all $(x, y) \in X \times Y$. For Boolean $f : X \times Y \to \{0, 1\}$ with $f^{-1}(1) \ne \emptyset$, let $C^1(f)$ be the minimum number of $1$-monochromatic rectangles $R \subseteq f^{-1}(1)$ covering $f^{-1}(1)$; its \emph{$1$-nondeterministic communication complexity} is $N^1(f) = \lceil \log_2 C^1(f) \rceil \le D(f)$.

\begin{definition}
A \emph{fooling set} for $f : X \times Y \to Z$ is a set $F \subseteq X \times Y$ of input pairs such that for any two distinct $(x, y), (x', y') \in F$, the four values $f(x, y), f(x', y'), f(x, y'), f(x', y)$ are not all equal. For Boolean $f : X \times Y \to \{0, 1\}$, a \emph{$1$-fooling set} is a fooling set $S \subseteq f^{-1}(1)$; equivalently, $f(x, y) = 1$ for all $(x, y) \in S$, and for all distinct $(x, y), (x', y') \in S$, at least one of $f(x, y')$ and $f(x', y)$ equals~$0$.
\end{definition}

This generalizes the monochromatic fooling sets of~\cite{kn}, where $f$ is constant on~$F$. Since every monochromatic rectangle contains at most one pair of a fooling set, every fooling set~$F$ satisfies $|F| \le \mathrm{Cov}_{\mathrm{frac}}(f) \le 2^{D(f)}$, and every nonempty $1$-fooling set~$S$ satisfies $|S| \le C^1(f)$ and $D(f) \ge N^1(f) \ge \lceil \log_2 |S| \rceil$~\cite{kn,kkn95}.

Half-duplex communication was introduced by Hoover, Impagliazzo, Mihajlin, and Smal~\cite{hims} in connection with circuit-depth lower bounds and the Karchmer--Raz--Wigderson conjecture~\cite{krw}. Alice and Bob communicate over a walkie-talkie channel: in each round, each player independently chooses to \emph{send~$0$}, \emph{send~$1$}, or \emph{receive}, giving three types of rounds:
\begin{itemize}
\item \emph{Normal round:} one player sends a bit~$a$ and the other receives~$a$.
\item \emph{Spent round:} both players send bits, and both messages are lost.
\item \emph{Silent round:} both players receive; in the \emph{adversary} model, an adversary delivers arbitrary (possibly distinct) bits $u, v \in \{0, 1\}$ to Alice and Bob, possibly depending on both inputs and the history.
\end{itemize}
Formally~\cite{hims}, let $E = \{\ssent{0}, \ssent{1}, \rrecv{0}, \rrecv{1}\}$ denote the local events ``sent~$0$/$1$'' and ``received~$0$/$1$''. A \emph{half-duplex protocol} for $f : X \times Y \to Z$ is a pair of finite rooted trees $(T_A, T_B)$ with leaves labeled by~$Z$, where each internal node has four outgoing edges labeled by elements of~$E$ and an action function from~$X$ (in~$T_A$) or~$Y$ (in~$T_B$) to $\{\text{send } 0, \text{send } 1, \text{receive}\}$. On input pair $(x, y)$, tokens start at the roots and move simultaneously along $(\ssent{a}, \rrecv{a})$ or $(\rrecv{b}, \ssent{b})$ in normal rounds (for $a, b \in \{0, 1\}$), $(\ssent{a}, \ssent{b})$ in spent rounds, and $(\rrecv{u}, \rrecv{v})$ for adversary-chosen $u, v \in \{0, 1\}$ in silent rounds. The protocol \emph{computes}~$f$ if for all $(x, y) \in X \times Y$ and all adversary choices both tokens reach leaves simultaneously with label $f(x, y)$; we define $\Dhd(f) = \min \max(\operatorname{depth}(T_A), \operatorname{depth}(T_B))$ over all such protocols.

Hoover et al.~\cite{hims} showed $\frac{1}{2} D(f) \le \Dhd(f) \le D(f)$ and asked (Open Problem~3 of~\cite{hims}) whether some $f : \{0, 1\}^m \times \{0, 1\}^m \to \{0, 1\}$ satisfies both $D(f) \ge m - o(m)$ and $\Dhd(f) \le \alpha m + o(m)$ for some $\alpha < 1$. Vereshchagin and Dektiarev~\cite{dv25} first showed that $\Dhd(f) < D(f)$ is possible, for partial functions and total non-Boolean functions (giving a $5$ versus~$6$ gap for a total function in the adversary model).

Kuptsov~\cite{kuptsov26b} gave the first linear separation between $\Dhd$ and both $D$ and $N^1$ for total Boolean functions, constructing $F_n : \{0, 1\}^n \times \{0, 1\}^n \to \{0, 1\}$ via fractional covers with asymptotic ratio $\limsup_{n \to \infty} \Dhd(F_n)/D(F_n) \le 4/\log_2 17 \approx 0.9786$ (equivalently $D(F_n)/\Dhd(F_n) \ge (\log_2 17)/4 - o(1)$, with $(\log_2 17)/4 \approx 1.0219$). However, his functions satisfy $D(F_n) \le (\frac{1}{5}\log_2 28)n + O(1) \approx 0.9615 n + O(1)$, so they do not answer Open Problem~3 of~\cite{hims}, and their lower bound relies on fractional covers rather than unordered fooling sets.

For specific functions, after earlier lower bounds for Equality, Inner Product~\cite{hims}, and Disjointness~\cite{dissu}, tight bounds $\Dhd = n + 1$ were proved for Equality, Disjointness, and Greater-Than~\cite{kuptsov,dek26} via \emph{ordered fooling sets} (which obey $|F| \le 2^{\Dhd(f)}$) and for Inner Product via a partition-rank bound~\cite{kuptsov26a}, while Dementiev et al.~\cite{dementiev26} showed $\Dhd = n + O(1)$ for uniformly random Boolean functions on $\{0, 1\}^n \times \{0, 1\}^n$.

For ordinary (unordered) fooling sets, $\frac{1}{2} D(f) \le \Dhd(f)$~\cite{hims} gives $|F| \le 4^{\Dhd(f)}$, and the five-rectangle double-covering argument of~\cite{hims,dissu} gives $|F| \le (5/2)^{\Dhd(f)}$ (sharpened in~\cite[Lemma~2.3]{kuptsov26b} to $|F| \le \mathrm{Cov}_{\mathrm{frac}}(f) \le \frac{4}{5}(5/2)^{\Dhd(f)}$ for $\Dhd(f) \ge 1$).

In this paper we prove lower and upper bounds on fooling-set size for $\Dhd$, improve the separation ratio of~\cite{kuptsov26b}, and answer Open Problem~3 of~\cite{hims}:
\begin{itemize}
\item \emph{Separation, large fooling sets, and Open Problem~3 of~\cite{hims} (Section~\ref{sec:separation}):} In Theorem~\ref{thm:separation}, for every $n \ge 1$, we construct a total Boolean function~$g_n$ on length-$n$ words over $5$-element alphabets (as the $n$-fold conjunction of a $5 \times 5$ base function~$f_0$) with a $1$-fooling set~$S_n$ of size~$5^n$, satisfying $2n + 1 \le \Dhd(g_n) \le 2n + 2$ and $\lceil n \log_2 5 \rceil = N^1(g_n) \le D(g_n) \le \lceil n \log_2 5 \rceil + 1$. Each copy of~$f_0$ uses two half-duplex rounds in an initial phase while contributing a factor of~$5 > 2^2$ to the $1$-fooling set, with the two closing rounds paid only once. Thus $\Dhd(g_n)/D(g_n)$ and $\Dhd(g_n)/N^1(g_n)$ both converge to $2/\log_2 5 < 0.8614$, and $|S_n| = \Omega((\sqrt{5})^{\Dhd(g_n)})$, showing that $\Dhd(f) \ge \log_2 |F|$ fails without ordering. Because $|S_n| = 5^n$ equals the domain size per player, encoding inputs in binary (Corollary~\ref{cor:hoover}) gives, for every $m \ge 3$, a total Boolean function $h_m : \{0, 1\}^m \times \{0, 1\}^m \to \{0, 1\}$ with $D(h_m) \ge m - 2$ and $\Dhd(h_m) \le (2/\log_2 5)m + 2$, answering Open Problem~3 of~\cite{hims} affirmatively.
\item \emph{Upper bound on fooling-set size (Section~\ref{sec:upper-fooling}):} In Theorem~\ref{thm:upper-fooling}, we prove that every function $f : X \times Y \to Z$ with $d = \Dhd(f)$ and every fooling set~$F$ of~$f$ satisfy
\[
|F| \le \left(\frac{29}{12}\right)^{d}; \qquad \text{equivalently, for nonempty } F, \qquad \Dhd(f) \ge \frac{\log_2 |F|}{\log_2(29/12)}.
\]
This improves the base $5/2$ above (and beats $\frac{4}{5}(5/2)^d$ for all $d \ge 7$). The proof adapts Lov\'asz's orthonormal-representation method~\cite{lovasz,knuth94} to the one-round confusability graph~\cite{shannon}, using twelve unit vectors in $\mathbb{R}^8$ and Bessel's inequality on tensor powers.
\end{itemize}
Together, Theorems~\ref{thm:separation} and~\ref{thm:upper-fooling} show that the smallest constant $c$ satisfying $|F| \le c^{\Dhd(f)}$ for all $f$ and $F$ lies in $[\sqrt{5}, 29/12] \approx [2.2361, 2.4167]$. Moreover, Theorem~\ref{thm:upper-fooling} limits what fooling sets can prove: fooling sets alone cannot push the asymptotic ratio $\Dhd(f)/D(f)$ or $\Dhd(f)/N^1(f)$ below $1/\log_2(29/12) > 0.7855$ (see Section~\ref{sec:open}).

\section{Linear Separation and Large Fooling Sets}\label{sec:separation}

Let $A = \{0, 1\}^2 \cup \{*\}$ and $B = \{1{:}0, 1{:}1, 2{:}0, 2{:}1, *\}$, where $t{:}c$ ($t \in \{1, 2\}$, $c \in \{0, 1\}$) encodes a query checking whether Alice's $t$-th bit equals~$c$. Define the base function $f_0 : A \times B \to \{0, 1\}$ by $f_0(a, *) = 1$ for all $a \in A$, $f_0(*, t{:}c) = 0$, and $f_0(a_1 a_2, t{:}c) = [a_t = c]$ (where $[P] \in \{0, 1\}$ equals~$1$ if $P$ holds and~$0$ otherwise). The truth table of~$f_0$ is
\[
\begin{array}{c|ccccc}
f_0 & 1{:}0 & 2{:}1 & 1{:}1 & 2{:}0 & * \\
\hline
00 & \mathbf{1} & 0 & 0 & 1 & 1 \\
01 & 1 & \mathbf{1} & 0 & 0 & 1 \\
11 & 0 & 1 & \mathbf{1} & 0 & 1 \\
10 & 0 & 0 & 1 & \mathbf{1} & 1 \\
*  & 0 & 0 & 0 & 0 & \mathbf{1}
\end{array}
\]
For $n \ge 1$, define $g_n : A^n \times B^n \to \{0, 1\}$ by $g_n((a^{(1)}, \dots, a^{(n)}), (b^{(1)}, \dots, b^{(n)})) = \bigwedge_{k=1}^n f_0(a^{(k)}, b^{(k)})$.

\begin{lemma}\label{lem:upper}
For every $n \ge 1$, $\Dhd(g_n) \le 2n + 2$.
\end{lemma}

\begin{proof}
Let $\mathbf{a} = (a^{(1)}, \dots, a^{(n)}) \in A^n$ and $\mathbf{b} = (b^{(1)}, \dots, b^{(n)}) \in B^n$. We construct a half-duplex protocol $(T_A, T_B)$ of depth $2n + 2$ that proceeds in two phases.

\emph{Phase 1 (rounds $1, \dots, 2n$).} For each $k = 1, \dots, n$, writing $(a, b) = (a^{(k)}, b^{(k)})$, the players' actions in rounds $2k - 1$ and $2k$ depend only on~$a$ and~$b$, respectively:
\begin{itemize}
\item \emph{Alice:} if $a = a_1 a_2 \in \{0, 1\}^2$, she sends $a_1$ in round $2k - 1$, sends $a_2$ in round $2k$, and sets a local bit $\alpha_k = 1$. If $a = *$, she receives in both rounds $2k - 1$ and $2k$, setting $\alpha_k = 1$ if she receives~$0$ in both rounds and $\alpha_k = 0$ if she receives~$1$ in at least one of them.
\item \emph{Bob:} if $b = *$, he sends~$0$ in both rounds $2k - 1$ and $2k$, and sets a local bit $\beta_k = 1$. If $b = t{:}c$, he receives a bit~$r$ in round $2k - 2 + t$, sets $\beta_k = [r = c]$, and sends~$1$ in the other round $2k + 1 - t$.
\end{itemize}
We verify that $\alpha_k \wedge \beta_k = f_0(a, b)$ for every~$k$ and every adversary choice:
\begin{enumerate}
\item $a \in \{0, 1\}^2$, $b = *$. Both rounds are spent, and $\alpha_k = \beta_k = 1 = f_0(a, b)$.
\item $a = *$, $b = *$. Both rounds are normal (Bob sends~$0$, Alice receives~$0$), so $\alpha_k = \beta_k = 1 = f_0(a, b)$.
\item $a = *$, $b = t{:}c$. In round $2k + 1 - t$, Bob sends~$1$ and Alice receives~$1$ (normal), forcing $\alpha_k = 0$ regardless of the adversary's bits in the silent round $2k - 2 + t$; thus $\alpha_k \wedge \beta_k = 0 = f_0(a, b)$.
\item $a = a_1 a_2 \in \{0, 1\}^2$, $b = t{:}c$. Alice sets $\alpha_k = 1$; round $2k + 1 - t$ is spent, and round $2k - 2 + t$ is normal (Alice sends $a_t$, Bob receives $r = a_t$), so $\beta_k = [a_t = c]$ and $\alpha_k \wedge \beta_k = f_0(a, b)$.
\end{enumerate}
Hence $\alpha = \bigwedge_{k=1}^n \alpha_k$ and $\beta = \bigwedge_{k=1}^n \beta_k$ always satisfy $\alpha \wedge \beta = \bigwedge_{k=1}^n (\alpha_k \wedge \beta_k) = g_n(\mathbf{a}, \mathbf{b})$. At depth~$2n$, each player's tree node records all events observed in rounds $1, \dots, 2n$, so $\alpha$ is determined by Alice's node and~$\mathbf{a}$, and $\beta$ is determined by Bob's node and~$\mathbf{b}$.

\emph{Phase 2 (rounds $2n + 1$ and $2n + 2$).} In round $2n + 1$, Alice sends~$\alpha$ and Bob receives; in round $2n + 2$, Bob sends~$\beta$ and Alice receives. Both rounds are normal, so both tokens reach depth-$(2n + 2)$ leaves simultaneously, whose last two edges are $(\ssent{\alpha}, \rrecv{\beta})$ in $T_A$ and $(\rrecv{\alpha}, \ssent{\beta})$ in $T_B$. Labeling each such leaf by $\alpha \wedge \beta$ (and unreachable leaves arbitrarily) gives a half-duplex protocol of depth $2n + 2$ for~$g_n$.
\end{proof}

We also use the following standard product property of $1$-fooling sets.

\begin{lemma}\label{lem:fooling-and}
If $f : X \times Y \to \{0, 1\}$ has a $1$-fooling set~$S$ of size~$m$, then for $n \ge 1$ the function $f^{\wedge n} : X^n \times Y^n \to \{0, 1\}$, $f^{\wedge n}((x^{(1)}, \dots, x^{(n)}), (y^{(1)}, \dots, y^{(n)})) = \bigwedge_{k=1}^n f(x^{(k)}, y^{(k)})$, has a $1$-fooling set of size~$m^n$.
\end{lemma}

\begin{proof}
Writing $\mathbf{x} = (x^{(1)}, \dots, x^{(n)}) \in X^n$ and $\mathbf{y} = (y^{(1)}, \dots, y^{(n)}) \in Y^n$, let $S_n = \{(\mathbf{x}, \mathbf{y}) \in X^n \times Y^n : (x^{(k)}, y^{(k)}) \in S \text{ for all } k\}$. Clearly $|S_n| = m^n$ and $f^{\wedge n} = 1$ on~$S_n$. For any distinct $(\mathbf{x}, \mathbf{y}), (\mathbf{x}', \mathbf{y}') \in S_n$, some coordinate~$k$ has $(x^{(k)}, y^{(k)}) \ne (x'^{(k)}, y'^{(k)})$. Since $S$ is a $1$-fooling set for~$f$, either $f(x^{(k)}, y'^{(k)}) = 0$ (forcing $f^{\wedge n}(\mathbf{x}, \mathbf{y}') = 0$) or $f(x'^{(k)}, y^{(k)}) = 0$ (forcing $f^{\wedge n}(\mathbf{x}', \mathbf{y}) = 0$). Thus $S_n$ is a $1$-fooling set for $f^{\wedge n}$.
\end{proof}

\begin{theorem}\label{thm:separation}
For every $n \ge 1$, the total Boolean function~$g_n$ defined above has a $1$-fooling set~$S_n$ of size~$5^n$ and satisfies
\[
2n + 1 \le \Dhd(g_n) \le 2n + 2
\qquad \text{and} \qquad
\lceil n \log_2 5 \rceil = N^1(g_n) \le D(g_n) \le \lceil n \log_2 5 \rceil + 1.
\]
In particular, $\Dhd(g_n) < N^1(g_n) \le D(g_n)$ for every $n \ge 7$, and
\[
\lim_{n \to \infty} \frac{\Dhd(g_n)}{D(g_n)} = \lim_{n \to \infty} \frac{\Dhd(g_n)}{N^1(g_n)} = \frac{2}{\log_2 5}.
\]
\end{theorem}

\begin{proof}
The upper bound $\Dhd(g_n) \le 2n + 2$ is Lemma~\ref{lem:upper}. For the trivial classical upper bound, Alice sends her input $\mathbf{a} \in A^n$ in $\lceil \log_2(5^n) \rceil = \lceil n \log_2 5 \rceil$ bits and Bob replies with $g_n(\mathbf{a}, \mathbf{b})$ in one bit, so $D(g_n) \le \lceil n \log_2 5 \rceil + 1$.

For the lower bound on $N^1(g_n)$, let $S = \{(x_1, y_1), \dots, (x_5, y_5)\}$ be the bold main diagonal $\{(00, 1{:}0),\allowbreak (01, 2{:}1),\allowbreak (11, 1{:}1),\allowbreak (10, 2{:}0),\allowbreak (*, *)\}$ in the truth table of~$f_0$. Every pair in~$S$ satisfies $f_0(x_i, y_i) = 1$. For any $1 \le i < j \le 5$: if $j = 5$, then $f_0(x_5, y_i) = f_0(*, y_i) = 0$; if $(i, j) = (1, 4)$, then $f_0(x_4, y_1) = f_0(10, 1{:}0) = 0$; and for all remaining pairs $1 \le i < j \le 4$, direct inspection of the table gives $f_0(x_i, y_j) = 0$. Thus $S$ is a $1$-fooling set of size~$5$ for~$f_0$. By Lemma~\ref{lem:fooling-and}, $g_n = f_0^{\wedge n}$ has a $1$-fooling set~$S_n$ of size~$5^n$, so $D(g_n) \ge N^1(g_n) \ge \lceil \log_2(5^n) \rceil = \lceil n \log_2 5 \rceil$. Conversely, covering $g_n^{-1}(1)$ by one $1$-monochromatic row rectangle $\{\mathbf{a}\} \times \{\mathbf{b} \in B^n : g_n(\mathbf{a}, \mathbf{b}) = 1\}$ per $\mathbf{a} \in A^n$ gives $C^1(g_n) \le |A^n| = 5^n$, hence $N^1(g_n) = \lceil n \log_2 5 \rceil$.

For the lower bound $\Dhd(g_n) \ge 2n + 1$, recall from~\cite{kuptsov,dek26} that an \emph{ordered fooling set} (called a \emph{triangular fooling sequence} in~\cite{kuptsov}) of size~$m$ for a function~$f$ is a sequence $((u_1, v_1), \dots, (u_m, v_m))$ such that for all $1 \le i < j \le m$, the three values $f(u_i, v_i)$, $f(u_j, v_j)$, and $f(u_i, v_j)$ are not all equal, and every such sequence satisfies $m \le 2^{\Dhd(f)}$. For~$f_0$, the sequence $((u_1, v_1), \dots, (u_4, v_4)) = ((*, *),\allowbreak (00, 1{:}0),\allowbreak (01, 2{:}1),\allowbreak (11, 1{:}1))$ satisfies $f_0(u_i, v_i) = 1$ for all~$i$ and $f_0(u_i, v_j) = 0$ for all $1 \le i < j \le 4$. Ordering its $n$-fold Cartesian power lexicographically yields $4^n$ input pairs on which $g_n$ equals~$1$ while every cross entry with $i < j$ equals~$0$ (as $f_0$ evaluates to~$0$ at the first differing coordinate). Appending the $0$-input $((*, \dots, *), (1{:}0, \dots, 1{:}0))$ yields an ordered fooling set of size $4^n + 1$ for~$g_n$ (for any earlier pair and this last pair, the diagonal values $1$ and~$0$ already differ), whence $\Dhd(g_n) \ge \lceil \log_2(4^n + 1) \rceil = 2n + 1$.

Finally, $5^7 = 78{,}125 > 65{,}536 = 4^8$, so for every $n \ge 7$ we have $5^n = 5^7 \cdot 5^{n-7} > 4^8 \cdot 4^{n-7} = 2^{2n+2}$, giving $D(g_n) \ge N^1(g_n) = \lceil n \log_2 5 \rceil \ge 2n + 3 > 2n + 2 \ge \Dhd(g_n)$. The two-sided bounds on $\Dhd(g_n)$, $N^1(g_n)$, and $D(g_n)$ immediately yield both limits.
\end{proof}

In particular, $|S_n| = 5^n \ge \frac{1}{5} \cdot 5^{\Dhd(g_n)/2}$, so the ordering condition in the bound $|F| \le 2^{\Dhd(f)}$ of~\cite{kuptsov,dek26} cannot be dropped. Moreover, since $\mathrm{Cov}_{\mathrm{frac}}(g_n) \ge |S_n| = 5^n$, both the asymptotic ratio $\limsup_{D(f) \to \infty} D(f)/\Dhd(f)$ and $\sup (\log_2 \mathrm{Cov}_{\mathrm{frac}}(f))/\Dhd(f)$ over non-constant total Boolean functions~$f$ (cf.\ Open Problem~1 of~\cite{kuptsov26b}) are at least $(\log_2 5)/2 \approx 1.1610$ (improving $(\log_2 17)/4 \approx 1.0219$; note that the non-asymptotic $\sup D(f)/\Dhd(f)$ is already at least $5/4$ via the depth-$4$ predicate of~\cite[Theorem~1.1]{kuptsov26b}).

\begin{corollary}\label{cor:hoover}
For every integer $m \ge 3$, there exists a total Boolean function $h_m : \{0, 1\}^m \times \{0, 1\}^m \to \{0, 1\}$ with
\[
m - 2 \le N^1(h_m) \le D(h_m) \le m + 1
\qquad \text{and} \qquad
\Dhd(h_m) \le \frac{2}{\log_2 5}\, m + 2.
\]
In particular, this answers Open Problem~3 of~\cite{hims} affirmatively with $\alpha = 2/\log_2 5$.
\end{corollary}

\begin{proof}
Set $n = \lfloor m / \log_2 5 \rfloor \ge 1$, so $5^n \le 2^m < 5^{n+1}$. Fix injections $\iota_A : A^n \hookrightarrow \{0, 1\}^m$ and $\iota_B : B^n \hookrightarrow \{0, 1\}^m$, and define $h_m(x, y) = g_n(\mathbf{a}, \mathbf{b})$ if $(x, y) = (\iota_A(\mathbf{a}), \iota_B(\mathbf{b}))$ for some $(\mathbf{a}, \mathbf{b}) \in A^n \times B^n$, and $h_m(x, y) = 0$ otherwise. The embedded set $\{(\iota_A(\mathbf{a}), \iota_B(\mathbf{b})) : (\mathbf{a}, \mathbf{b}) \in S_n\}$ is a $1$-fooling set of size~$5^n$ for~$h_m$. Since $n \log_2 5 > m - \log_2 5 > m - 3$, its ceiling is at least $m - 2$, giving $D(h_m) \ge N^1(h_m) \ge \lceil n \log_2 5 \rceil \ge m - 2$ (and $D(h_m) \le m + 1$ trivially).

For the half-duplex upper bound, modify Phase~1 of Lemma~\ref{lem:upper} as follows: if $x = \iota_A(\mathbf{a})$, Alice runs Phase~1 on~$\mathbf{a}$ to compute~$\alpha$, while if $x \notin \iota_A(A^n)$, she sends~$0$ in rounds $1, \dots, 2n$ and sets $\alpha = 0$; Bob acts symmetrically to compute~$\beta$. In Phase~2 (rounds $2n + 1$ and $2n + 2$), they exchange $\alpha$ and $\beta$ and output $\alpha \wedge \beta$. Whenever $x \notin \iota_A(A^n)$ or $y \notin \iota_B(B^n)$, we have $\alpha \wedge \beta = 0 = h_m(x, y)$ regardless of the adversary; otherwise $\alpha \wedge \beta = g_n(\mathbf{a}, \mathbf{b}) = h_m(x, y)$ by Lemma~\ref{lem:upper}. Thus $\Dhd(h_m) \le 2n + 2 \le (2/\log_2 5) m + 2$.
\end{proof}

\section{The Upper Bound \texorpdfstring{$(29/12)^d$}{(29/12)\textasciicircum d} on Fooling-Set Size}\label{sec:upper-fooling}

\begin{theorem}\label{thm:upper-fooling}
If $f : X \times Y \to Z$ satisfies $\Dhd(f) \le d$ for an integer $d \ge 0$, then every fooling set~$F$ of~$f$ has at most $(29/12)^d$ input pairs. Equivalently, for every nonempty fooling set~$F$ of~$f$,
\[
\Dhd(f) \ge \frac{\log_2 |F|}{\log_2(29/12)}.
\]
\end{theorem}

\subsection{One round: local events, symbols, and patterns}\label{subsec:one-round}

Recall that in one round each player observes a local event from $E = \{\ssent{0}, \ssent{1}, \rrecv{0}, \rrecv{1}\}$. A pair $(\alpha, \beta) \in E \times E$ of Alice's and Bob's local events is \emph{consistent} if it can occur in a single round: whenever one player sends and the other receives, the received bit equals the sent bit. There are $12$ consistent pairs, which we call \emph{symbols}:

\begin{center}
\begin{tabular}{lcccc}
\toprule
Alice $\backslash$ Bob & $\ssent{0}$ & $\ssent{1}$ & $\rrecv{0}$ & $\rrecv{1}$ \\
\midrule
$\ssent{0}$ & $s_{00}$ & $s_{01}$ & $\SR_0$ & not consistent \\
$\ssent{1}$ & $s_{10}$ & $s_{11}$ & not consistent & $\SR_1$ \\
$\rrecv{0}$ & $\RS_0$ & not consistent & $\sil_{00}$ & $\sil_{01}$ \\
$\rrecv{1}$ & not consistent & $\RS_1$ & $\sil_{10}$ & $\sil_{11}$ \\
\bottomrule
\end{tabular}
\end{center}

Thus, for $a, b, u, v \in \{0, 1\}$, $s_{ab} = (\ssent{a}, \ssent{b})$, $\SR_a = (\ssent{a}, \rrecv{a})$, $\RS_b = (\rrecv{b}, \ssent{b})$, and $\sil_{uv} = (\rrecv{u}, \rrecv{v})$. We call the eight symbols $s_{ab}, \SR_a, \RS_b$ \emph{outcomes}, and the four symbols $\sil_{uv}$ \emph{silent symbols}.

\paragraph{Patterns.}
A \emph{pattern} is a product set $U \times V \subseteq E \times E$ such that every pair in $U \times V$ is consistent. We use five patterns:
\begin{itemize}
\item $\SSpat = \{\ssent{0}, \ssent{1}\} \times \{\ssent{0}, \ssent{1}\} = \{s_{00}, s_{01}, s_{10}, s_{11}\}$;
\item $D_{uv} = \{\ssent{v}, \rrecv{u}\} \times \{\ssent{u}, \rrecv{v}\} = \{s_{vu}, \SR_v, \RS_u, \sil_{uv}\}$, for $u, v \in \{0, 1\}$.
\end{itemize}
The patterns overlap: $s_{ab}$ lies in $\SSpat$ and $D_{ba}$; $\SR_a$ lies in $D_{0a}$ and $D_{1a}$; $\RS_b$ lies in $D_{b0}$ and $D_{b1}$; and $\sil_{uv}$ lies only in $D_{uv}$. Any two distinct patterns share at most one symbol.

\paragraph{Confusable and separated symbols.}
Following Shannon's notion of confusability~\cite{shannon}, two symbols are \emph{confusable} if they are equal or one of the five patterns contains both; otherwise they are \emph{separated}. Among the $\binom{12}{2} = 66$ pairs of distinct symbols, $5 \times \binom{4}{2} = 30$ are confusable (six in each pattern) and $36$ are separated. The separated pairs fall into five classes:
\begin{enumerate}
\item two distinct silent symbols ($6$ pairs);
\item $\sil_{uv}$ and an outcome outside $D_{uv}$ ($20$ pairs);
\item $\SR_0$ and $\SR_1$; $\RS_0$ and $\RS_1$ ($2$ pairs);
\item $s_{ab}$ and $\SR_{1-a}$ ($4$ pairs);
\item $s_{ab}$ and $\RS_{1-b}$ ($4$ pairs).
\end{enumerate}
Note that we exclude the sixth consistent product set $\{\rrecv{0}, \rrecv{1}\}^2$ so that distinct silent symbols are separated (which is needed below to distinguish different adversary branches of the same input pair).

\subsection{Runs and structural lemmas}\label{subsec:runs}

Let $(T_A, T_B)$ be a half-duplex protocol of depth at most~$d$ computing $f : X \times Y \to Z$. Assume $d \ge 1$. Without loss of generality every leaf of $T_A$ and $T_B$ lies at depth exactly~$d$: as in~\cite{dek26}, we replace each leaf at depth $k < d$ with label~$z$ by a complete depth-$(d - k)$ subtree whose internal nodes always choose ``send~$0$'' and whose leaves carry label~$z$ ($d - k$ spent rounds).

A \emph{run} of an input pair $(x, y) \in X \times Y$ is a sequence $r = (r_1, \dots, r_d)$ of $d$ symbols that can occur along an execution of $(T_A, T_B)$ on $(x, y)$ for some adversary choices. Writing $r_t = (\alpha_t, \beta_t) \in E \times E$, Alice's \emph{view} in~$r$ is $(\alpha_1, \dots, \alpha_d)$ and Bob's \emph{view} is $(\beta_1, \dots, \beta_d)$. Alice's action in round~$t$ is determined by~$x$ and $(\alpha_1, \dots, \alpha_{t-1})$, and her output is determined by her view; the analogous statement holds for Bob. Let $R(x, y)$ denote the set of all runs of $(x, y)$.

\begin{lemma}[Cross pairs]\label{lem:cross}
Let $r \in R(x, y)$ and $r' \in R(x', y')$. Suppose that in every round $t \in \{1, \dots, d\}$ the symbols $r_t$ and $r'_t$ are confusable. Then $f(x, y) = f(x', y') = f(x, y') = f(x', y)$.
\end{lemma}

\begin{proof}
Write $r_t = (\alpha_t, \beta_t)$ and $r'_t = (\alpha'_t, \beta'_t)$. In each round~$t$, some pattern $U_t \times V_t$ contains both $r_t$ and $r'_t$ (if $r_t = r'_t$, take any pattern containing that symbol). Hence $(\alpha_t, \beta'_t) \in U_t \times V_t$ is consistent for all~$t$.

We claim that $((\alpha_1, \beta'_1), \dots, (\alpha_d, \beta'_d))$ belongs to $R(x, y')$. By induction on $t = 1, \dots, d$, suppose the first $t - 1$ rounds produced $(\alpha_1, \beta'_1), \dots, (\alpha_{t-1}, \beta'_{t-1})$. Then Alice holds~$x$ and has observed $(\alpha_1, \dots, \alpha_{t-1})$, exactly as in~$r$, so in round~$t$ she takes the same action as in $\alpha_t$. Bob holds~$y'$ and has observed $(\beta'_1, \dots, \beta'_{t-1})$, exactly as in~$r'$, so he takes the same action as in $\beta'_t$. Since $(\alpha_t, \beta'_t)$ is consistent, if one player sends and the other receives then the receiver gets the bit specified by $\alpha_t$ or $\beta'_t$; if both send, both messages are lost; and if both receive, the adversary can deliver the bits specified by $\alpha_t$ and $\beta'_t$. Thus round~$t$ can yield $(\alpha_t, \beta'_t)$, completing the induction.

In this run of $(x, y')$, Alice has the same view as in the run~$r$ of $(x, y)$, so she outputs the same value, which equals $f(x, y)$ by correctness on $(x, y)$ and $f(x, y')$ by correctness on $(x, y')$; hence $f(x, y') = f(x, y)$. Bob has the same view as in~$r'$, giving $f(x, y') = f(x', y')$. The input pair $(x', y)$ is treated symmetrically using $((\alpha'_1, \beta_1), \dots, (\alpha'_d, \beta_d))$.
\end{proof}

\begin{corollary}\label{cor:cross}
Let $(x, y)$ and $(x', y')$ be two distinct input pairs in a fooling set~$F$ of~$f$, and let $r \in R(x, y)$, $r' \in R(x', y')$. Then there is a round~$t$ in which $r_t$ and $r'_t$ are separated.
\end{corollary}

\begin{lemma}[Runs of one input pair]\label{lem:one-pair}
Let $(x, y) \in X \times Y$, and for $r \in R(x, y)$ let $\nu(r)$ be the number of silent symbols in~$r$. Then:
\begin{enumerate}
\item[(a)] If $r, r' \in R(x, y)$ are distinct runs of $(x, y)$, then in the first round where they differ both symbols are distinct silent symbols, hence separated.
\item[(b)] $\displaystyle \sum_{r \in R(x, y)} 4^{-\nu(r)} = 1$.
\end{enumerate}
\end{lemma}

\begin{proof}
(a) Let $t$ be the first round where $r_t \ne r'_t$. Before round~$t$ both players have identical views in~$r$ and~$r'$, so they perform the same actions in round~$t$. If at least one player sends, the round-$t$ symbol is uniquely determined by their actions. Therefore both players must receive, and $r_t, r'_t$ are distinct silent symbols.

(b) Suppose the adversary chooses two independent uniformly random bits in every silent round. Because non-silent rounds are deterministic and each silent round branches into four equally likely silent symbols, each run $r \in R(x, y)$ occurs with probability $4^{-\nu(r)}$. Since the runs in $R(x, y)$ are mutually exclusive and exhaustive, these probabilities sum to~$1$.
\end{proof}

\subsection{Twelve vectors in \texorpdfstring{$\mathbb{R}^8$}{R\textasciicircum 8} and proof of Theorem~\ref{thm:upper-fooling}}\label{subsec:vectors}

\begin{lemma}\label{lem:vectors}
There exist unit vectors $h$ and $\psi(\sigma)$ in $\mathbb{R}^8$, one $\psi(\sigma)$ for each of the $12$ symbols~$\sigma$, such that:
\begin{enumerate}
\item[(i)] $\langle \psi(\sigma), \psi(\tau) \rangle = 0$ whenever $\sigma$ and $\tau$ are separated;
\item[(ii)] $\langle h, \psi(\sigma) \rangle = 2\gamma$ for each of the eight outcomes and $\langle h, \psi(\sigma) \rangle = \gamma$ for each of the four silent symbols, where $\gamma = \sqrt{3/29}$.
\end{enumerate}
\end{lemma}

\begin{proof}
Take an orthonormal basis $\{e_{00}, e_{01}, e_{10}, e_{11}, w_0, w_A, w_B, w_s\}$ of $\mathbb{R}^8$: here $e_{uv}$ corresponds to the pattern $D_{uv}$, $w_s$ corresponds to the spent-round pattern $\SSpat$, $w_0$ is a common direction shared by all outcomes, and $w_A, w_B$ encode the signs of Alice's and Bob's sent bits (so opposite sent bits cancel $w_0$ on separated outcome pairs). Set, for $a, b, u, v \in \{0, 1\}$,
\begin{align*}
\psi(\sil_{uv}) &= e_{uv}, \\
\psi(\SR_a) &= \frac{1}{2}(e_{0a} + e_{1a}) + \frac{1}{2} w_0 + \frac{(-1)^a}{2} w_A, \\
\psi(\RS_b) &= \frac{1}{2}(e_{b0} + e_{b1}) + \frac{1}{2} w_0 + \frac{(-1)^b}{2} w_B, \\
\psi(s_{ab}) &= \frac{1}{2} e_{ba} + \frac{1}{3} w_0 + \frac{(-1)^a}{3} w_A + \frac{(-1)^b}{3} w_B + \sqrt{\frac{5}{12}}\, w_s, \\
h &= \gamma\left(e_{00} + e_{01} + e_{10} + e_{11} + 2 w_0 + \sqrt{\frac{5}{3}}\, w_s\right).
\end{align*}
Each symbol has nonzero $e_{uv}$-coordinates precisely for the patterns $D_{uv}$ that contain it (with coefficient~$1$ for silent symbols and $1/2$ for outcomes). Moreover, the construction is symmetric under swapping Alice and Bob: exchanging $e_{uv} \leftrightarrow e_{vu}$ and $w_A \leftrightarrow w_B$ sends $\sil_{uv} \leftrightarrow \sil_{vu}$, $\SR_a \leftrightarrow \RS_a$, $s_{ab} \leftrightarrow s_{ba}$, and fixes~$h$.

\emph{Unit norms.} We have $\|\psi(\sil_{uv})\|^2 = 1$, $\|\psi(\SR_a)\|^2 = \frac{1}{4} + \frac{1}{4} + \frac{1}{4} + \frac{1}{4} = 1$ (and by symmetry $\|\psi(\RS_b)\|^2 = 1$), $\|\psi(s_{ab})\|^2 = \frac{1}{4} + \frac{1}{9} + \frac{1}{9} + \frac{1}{9} + \frac{5}{12} = 1$, and $\|h\|^2 = \frac{3}{29}\bigl(4 + 4 + \frac{5}{3}\bigr) = 1$.

\emph{Condition~(i).} We check the five classes of separated pairs from Section~\ref{subsec:one-round}:
\begin{enumerate}
\item Two distinct silent symbols: $e_{uv}$ and $e_{u'v'}$ are distinct basis vectors.
\item $\sil_{uv}$ and an outcome outside $D_{uv}$: the outcome has no $e_{uv}$-coordinate.
\item $\SR_0$ and $\SR_1$: their $e$-coordinates are disjoint, and their $w_0, w_A$ coordinates contribute $\frac{1}{4} - \frac{1}{4} = 0$. The pair $\RS_0, \RS_1$ follows by Alice--Bob symmetry.
\item $s_{ab}$ and $\SR_{1-a}$: their $e$-coordinates are disjoint ($e_{ba}$ versus $e_{0,1-a}, e_{1,1-a}$), and their $w_0, w_A$ coordinates contribute $\frac{1}{3}\cdot\frac{1}{2} + \frac{(-1)^a}{3}\cdot\frac{(-1)^{1-a}}{2} = \frac{1}{6} - \frac{1}{6} = 0$.
\item $s_{ab}$ and $\RS_{1-b}$: follows from class~4 by Alice--Bob symmetry.
\end{enumerate}

\emph{Condition~(ii).} We compute $\langle h, \psi(\sil_{uv}) \rangle = \gamma$, $\langle h, \psi(\SR_a) \rangle = \gamma\bigl(\frac{1}{2} + \frac{1}{2} + 2 \cdot \frac{1}{2}\bigr) = 2\gamma$ (and by symmetry $\langle h, \psi(\RS_b) \rangle = 2\gamma$), and
\[
\langle h, \psi(s_{ab}) \rangle = \gamma\left(\frac{1}{2} + \frac{2}{3} + \sqrt{\frac{5}{12}}\sqrt{\frac{5}{3}}\right) = \gamma\left(\frac{1}{2} + \frac{2}{3} + \frac{5}{6}\right) = 2\gamma. \qedhere
\]
\end{proof}

\begin{proof}[Proof of Theorem~\ref{thm:upper-fooling}]
For $d = 0$, $f$ is constant and $|F| \le 1 = (29/12)^0$; assume $d \ge 1$ and standardize the protocol to uniform depth~$d$ as in Section~\ref{subsec:runs}. For each run $r = (r_1, \dots, r_d)$, define the unit vector
\[
\psi(r) = \psi(r_1) \otimes \dots \otimes \psi(r_d) \in (\mathbb{R}^8)^{\otimes d},
\]
and let $\mathbf{h} = h \otimes \dots \otimes h \in (\mathbb{R}^8)^{\otimes d}$ ($d$ factors), also a unit vector. Since $\langle \xi_1 \otimes \dots \otimes \xi_d, \eta_1 \otimes \dots \otimes \eta_d \rangle = \prod_{t=1}^d \langle \xi_t, \eta_t \rangle$, Lemma~\ref{lem:vectors}(i) implies $\langle \psi(r), \psi(r') \rangle = 0$ whenever $r$ and $r'$ have separated symbols in some round.

Let $F$ be a fooling set of~$f$, and consider the indexed family of unit vectors $(\psi(r))_{(x, y) \in F,\, r \in R(x, y)}$:
\begin{itemize}
\item two distinct runs of a pair $(x, y) \in F$ are separated in some round by Lemma~\ref{lem:one-pair}(a), so their vectors are orthogonal;
\item two runs of distinct input pairs $(x, y), (x', y') \in F$ are separated in some round by Corollary~\ref{cor:cross}, so their vectors are orthogonal (in particular, $R(x, y) \cap R(x', y') = \emptyset$).
\end{itemize}
Hence $(\psi(r))_{(x, y) \in F,\, r \in R(x, y)}$ is an orthonormal system in $(\mathbb{R}^8)^{\otimes d}$. For any run~$r$ with $\nu(r)$ silent symbols, Lemma~\ref{lem:vectors}(ii) gives
\[
\langle \mathbf{h}, \psi(r) \rangle = \prod_{t=1}^d \langle h, \psi(r_t) \rangle = \gamma^{\nu(r)} (2\gamma)^{d - \nu(r)} = 2^{-\nu(r)} (2\gamma)^d.
\]
Applying Bessel's inequality to~$\mathbf{h}$ and then Lemma~\ref{lem:one-pair}(b) yields
\[
1 = \|\mathbf{h}\|^2 \ge \sum_{(x, y) \in F} \sum_{r \in R(x, y)} \langle \mathbf{h}, \psi(r) \rangle^2 = (2\gamma)^{2d} \sum_{(x, y) \in F} \sum_{r \in R(x, y)} 4^{-\nu(r)} = |F| \left(\frac{12}{29}\right)^d.
\]
Therefore $|F| \le (29/12)^d$. Setting $d = \Dhd(f)$ and taking logarithms (for nonempty~$F$) yields $\Dhd(f) \ge \log_2 |F| / \log_2(29/12)$.
\end{proof}

\section{Tightness, Special Cases, and Limits of the Method}\label{sec:limits}

\begin{proposition}[Fooling sets without silent rounds]\label{prop:silent-free}
If a depth-$d$ half-duplex protocol computing~$f$ executes no silent rounds on any input pair of a fooling set~$F$, then $|F| \le (7/3)^d$.
\end{proposition}

\begin{proof}
Standardizing the protocol to uniform depth~$d$ with spent rounds (Section~\ref{subsec:runs}) introduces no silent rounds. Thus each $(x, y) \in F$ has a single run $r \in R(x, y)$ consisting solely of the eight outcomes, and runs of distinct pairs in~$F$ are separated in some round by Corollary~\ref{cor:cross}. Using an orthonormal basis $\{w_0, w_A, w_B, w_s\}$ of $\mathbb{R}^4$, define (for $a, b \in \{0, 1\}$)
\begin{align*}
\psi(\SR_a) &= \frac{w_0 + (-1)^a w_A}{\sqrt{2}}, \qquad
\psi(\RS_b) = \frac{w_0 + (-1)^b w_B}{\sqrt{2}}, \\
\psi(s_{ab}) &= \frac{\sqrt{2}}{3}\bigl(w_0 + (-1)^a w_A + (-1)^b w_B\bigr) + \frac{1}{\sqrt{3}}\, w_s, \qquad
h = \sqrt{\frac{6}{7}}\, w_0 + \sqrt{\frac{1}{7}}\, w_s.
\end{align*}
Direct verification shows that all vectors have unit norm, all separated outcome pairs (classes~3--5 of Section~\ref{subsec:one-round}) are orthogonal, and every outcome satisfies $\langle h, \psi(\sigma) \rangle = \sqrt{3/7}$. Repeating the tensor-power Bessel argument of Theorem~\ref{thm:upper-fooling} yields $1 \ge |F| (3/7)^d$, hence $|F| \le (7/3)^d$.
\end{proof}

In particular, if an optimal protocol for~$f$ executes no silent rounds on~$F$ and $|F| \ge 2$, then $\Dhd(f) \ge \log_2 |F| / \log_2(7/3) > 0.8180 \log_2 |F|$. Note that Proposition~\ref{prop:silent-free} still allows silent rounds outside~$F$ (including on cross pairs), as happens in Lemma~\ref{lem:upper} for the $1$-fooling set~$S_n$ of Theorem~\ref{thm:separation}.

\begin{remark}[Pattern bound and Lov\'asz theta interpretation]
For comparison, taking a $5$-dimensional space with one orthonormal basis vector for each pattern ($p_{\SSpat}$ and $p_{uv}$ for $u, v \in \{0, 1\}$) and defining $\psi(\sigma)$ as the normalized sum of the basis vectors of the patterns containing~$\sigma$ satisfies Lemma~\ref{lem:vectors}(i) automatically. Taking $h = \frac{1}{\sqrt{5}}\bigl(p_{\SSpat} + \sum_{u,v} p_{uv}\bigr)$ gives $\langle h, \psi(\sigma) \rangle^2 = 2/5$ for all eight outcomes and $1/5 > \frac{1}{4}\cdot\frac{2}{5}$ for all four silent symbols, recovering the $(5/2)^d$ bound implicit in the five-rectangle double-covering argument of~\cite{hims,dissu}. The three extra coordinates $w_0, w_A, w_B$ (beyond the five pattern directions $e_{uv}$ and $w_s$) in Lemma~\ref{lem:vectors} improve the exponential base from $5/2$ to $29/12$. In graph-theoretic terms, Lemma~\ref{lem:vectors} gives an orthonormal representation of the $12$-vertex confusability graph~\cite{shannon} (whose edges are the confusable pairs of distinct symbols), and by Lemma~\ref{lem:vectors} and Proposition~\ref{prop:opt} below (since negating any $\psi(\sigma)$ preserves Lemma~\ref{lem:vectors}(i)), $1/(2\gamma)^2 = 29/12$ is its vertex-weighted Lov\'asz theta number in the min--max orthonormal-representation formulation $\min_{h, \psi} \max_\sigma w_\sigma / \langle h, \psi(\sigma) \rangle^2$~\cite{lovasz,knuth94}, with weights $w_\sigma = 1$ on outcomes and $w_\sigma = 1/4$ on silent symbols. Similarly, Proposition~\ref{prop:silent-free} bounds the unweighted theta number of the $8$-vertex outcome confusability graph by~$7/3$.
\end{remark}

\begin{proposition}[Optimality of $29/12$ for Lemma~\ref{lem:vectors}]\label{prop:opt}
No unit vectors $h$ and $\psi(\sigma)$ (in any real inner product space) satisfy Lemma~\ref{lem:vectors}(i) together with $\langle h, \psi(\sigma) \rangle \ge 2\gamma$ on outcomes and $\langle h, \psi(\sigma) \rangle \ge \gamma$ on silent symbols for any $\gamma > \sqrt{3/29}$.
\end{proposition}

\begin{proof}
For any unit vectors $h$ and $\psi(\sigma)$ satisfying Lemma~\ref{lem:vectors}(i) with $\langle h, \psi(\sigma) \rangle \ge 2\gamma$ on outcomes and $\langle h, \psi(\sigma) \rangle \ge \gamma$ on silent symbols (for $\gamma \ge 0$), form the five linear combinations (summing over $a, b, u, v \in \{0, 1\}$):
\begin{align*}
v_0 &= 6\sum_{a,b}\psi(s_{ab}) + 8\sum_a\psi(\SR_a) + 8\sum_b\psi(\RS_b) + \sum_{u,v}\psi(\sil_{uv}), \\
v_A &= 6\sum_{a,b}(-1)^a\psi(s_{ab}) - 8\sum_a(-1)^a\psi(\SR_a) + \sum_{u,v}(-1)^v\psi(\sil_{uv}), \\
v_B &= 6\sum_{a,b}(-1)^b\psi(s_{ab}) - 8\sum_b(-1)^b\psi(\RS_b) + \sum_{u,v}(-1)^u\psi(\sil_{uv}), \\
v_{AB} &= 2\sum_{a,b}(-1)^{a+b}\psi(s_{ab}) - \sum_{u,v}(-1)^{u+v}\psi(\sil_{uv}), \qquad
v_{\mathrm{diff}} = \sum_a\psi(\SR_a) - \sum_b\psi(\RS_b).
\end{align*}
(These are the four linear dependencies among the Lemma~\ref{lem:vectors} vectors, together with the combination~$v_0$ that yields a multiple of~$h$.) Consider the weighted sum of squared norms
\[
S = \|v_0\|^2 + \|v_A\|^2 + \|v_B\|^2 + 9\|v_{AB}\|^2 + 64\|v_{\mathrm{diff}}\|^2.
\]
Expanding the five squared norms in~$S$ into diagonal terms $\|\psi(\sigma)\|^2$ and cross terms $2\langle \psi(\sigma), \psi(\tau) \rangle$:
\begin{itemize}
\item \emph{Separated pairs:} every separated pair $\{\sigma, \tau\}$ contributes~$0$ because $\langle \psi(\sigma), \psi(\tau) \rangle = 0$ by Lemma~\ref{lem:vectors}(i).
\item \emph{Confusable pairs:} for each unordered pair $\{\sigma, \tau\}$ of distinct confusable symbols, the coefficient of $2\langle \psi(\sigma), \psi(\tau) \rangle$ in~$S$ is the weighted sum of coefficient products across $v_0, v_A, v_B, v_{AB}, v_{\mathrm{diff}}$. Checking the six symmetry types of the $30$ confusable pairs (using Alice--Bob symmetry between $v_A$ and $v_B$):
\begin{itemize}
\item $s_{ab}$ and $s_{a, 1-b}$ (or $s_{1-a, b}$, $2 + 2$ pairs): $6^2 + 6^2 - 6^2 - 9 \cdot 2^2 = 0$;
\item $s_{ab}$ and $s_{1-a, 1-b}$ ($2$ pairs): $6^2 - 6^2 - 6^2 + 9 \cdot 2^2 = 0$;
\item $s_{ab}$ and $\SR_a$ (or $\RS_b$, $4 + 4$ pairs): $6 \cdot 8 + 6(-8) = 0$;
\item $s_{ab}$ and $\sil_{ba}$ ($4$ pairs, with $u = b, v = a$): $6 \cdot 1 + 6 \cdot 1 + 6 \cdot 1 + 9 \cdot 2(-1) = 0$;
\item $\SR_a$ and $\RS_b$ ($4$ pairs): $8 \cdot 8 + 64 \cdot 1(-1) = 0$;
\item $\SR_a$ and $\sil_{ua}$ (or $\RS_b$ and $\sil_{bv}$, $4 + 4$ pairs): $8 \cdot 1 + (-8) \cdot 1 = 0$.
\end{itemize}
Hence every confusable pair has total coefficient~$0$.
\item \emph{Diagonal terms:} since $\|\psi(\sigma)\|^2 = 1$ for all~$\sigma$, summing the squared coefficients in each vector gives
\begin{align*}
\text{diag}(\|v_0\|^2) &= 4 \cdot 6^2 + 2 \cdot 8^2 + 2 \cdot 8^2 + 4 \cdot 1^2 = 404, \\
\text{diag}(\|v_A\|^2) &= \text{diag}(\|v_B\|^2) = 4 \cdot 6^2 + 2 \cdot 8^2 + 4 \cdot 1^2 = 276, \\
\text{diag}(\|v_{AB}\|^2) &= 4 \cdot 2^2 + 4 \cdot 1^2 = 20, \qquad
\text{diag}(\|v_{\mathrm{diff}}\|^2) = 2 \cdot 1^2 + 2 \cdot 1^2 = 4,
\end{align*}
so only the diagonal terms survive and $S = 404 + 276 + 276 + 9 \cdot 20 + 64 \cdot 4 = 1392$.
\end{itemize}
On the other hand, since every coefficient in~$v_0$ is positive,
\[
\langle h, v_0 \rangle \ge (6 \cdot 4 + 8 \cdot 2 + 8 \cdot 2) \cdot 2\gamma + (1 \cdot 4) \cdot \gamma = 58 \cdot 2\gamma \ge 0.
\]
Applying Cauchy--Schwarz to $h$ and $v_0$ (with $\|h\| = 1$) gives
\[
1392 = S \ge \|v_0\|^2 = \|h\|^2 \|v_0\|^2 \ge \langle h, v_0 \rangle^2 \ge (58 \cdot 2\gamma)^2,
\]
whence $(2\gamma)^2 \le 1392 / 58^2 = 12/29$, i.e., $\gamma \le \sqrt{3/29}$.
\end{proof}

Finally, the protocol and function~$f$ enter the proof of Theorem~\ref{thm:upper-fooling} solely through Corollary~\ref{cor:cross} and Lemma~\ref{lem:one-pair}; the next proposition shows that no argument using only these two properties can improve the upper bound below $12^{d/3}$.

\begin{proposition}[Barrier of $12^{d/3}$ for the pairwise-separation framework]\label{prop:barrier}
For every $d = 3k$ ($k \ge 1$), there exist $12^k = (12^{1/3})^d$ length-$d$ sequences of outcomes (with no silent symbols) that are pairwise separated in at least one round. Consequently, no argument relying solely on Corollary~\ref{cor:cross} and Lemma~\ref{lem:one-pair} can improve the upper bound in Theorem~\ref{thm:upper-fooling} below $(12^{1/3})^d$.
\end{proposition}

\begin{proof}
Consider the twelve $3$-round runs
\[
(\RS_a, \SR_b, s_{ab}), \qquad (\SR_b, s_{ab}, \RS_{1-a}), \qquad (s_{ab}, \RS_{1-a}, \SR_{1-b}) \qquad (a, b \in \{0, 1\}).
\]
Within the same block of four, differing $a$ or $b$ separates a $\SR$ or $\RS$ coordinate (class~3). Across two distinct blocks, the two rounds pairing $s$ with $\SR$ or $\RS$ test complementary bit conditions, so one of the two rounds is separated by class~4 or class~5 (for confusability between blocks~1 and~2, round~2 requires $b = a'$ while round~3 requires $b = 1 - a'$; between blocks~2 and~3, round~1 requires $b' = a''$ while round~2 requires $b' = 1 - a''$; between blocks~1 and~3, round~1 requires $a = b''$ while round~3 requires $a = 1 - b''$). Taking $k$-fold concatenations yields $12^k$ length-$3k$ sequences of outcomes that are pairwise separated in at least one coordinate. Assigning these sequences as singleton run sets satisfies Lemma~\ref{lem:one-pair} trivially (as no silent symbols occur) as well as the separation conclusion of Corollary~\ref{cor:cross}.
\end{proof}

In graph-theoretic terms, Proposition~\ref{prop:barrier} gives a lower bound of $12^{1/3} \approx 2.2894$ on the Shannon capacity~\cite{shannon,lovasz} of the $8$-vertex outcome confusability graph (strictly above the base $\sqrt{5} \approx 2.2361$ of Theorem~\ref{thm:separation}).

\section{Open Questions}\label{sec:open}

Two problems remain open:
\begin{enumerate}
\item Determine $\liminf_{D(f) \to \infty} \Dhd(f)/D(f)$ and $\liminf_{N^1(f) \to \infty} \Dhd(f)/N^1(f)$ over non-constant total Boolean functions~$f$ (cf.\ Open Problem~1 of~\cite{kuptsov26b}).

To bound the second $\liminf$ from below, standardize an optimal protocol for~$f$ to uniform depth $d = \Dhd(f) \ge 1$ (Section~\ref{subsec:runs}) and fix the adversary to deliver $(0, 0)$ in every silent round (as in~\cite[Theorem~13]{dissu}). Every resulting run uses only symbols in $D_{00} \cup D_{11} \cup \SSpat$, so assigning each $(x, y) \in X \times Y$ to a sequence $\mathbf{P} \in \{D_{00}, D_{11}, \SSpat\}^d$ containing its run partitions $X \times Y$ into at most $3^d$ classes~$S_{\mathbf{P}}$. For each nonempty class~$S_{\mathbf{P}}$, any two pairs in~$S_{\mathbf{P}}$ have roundwise-confusable runs, so Lemma~\ref{lem:cross} implies that $f$ is constant on the smallest rectangle $X_{\mathbf{P}} \times Y_{\mathbf{P}}$ containing~$S_{\mathbf{P}}$ (where $X_{\mathbf{P}} = \{x : \exists y,\, (x, y) \in S_{\mathbf{P}}\}$ and $Y_{\mathbf{P}} = \{y : \exists x,\, (x, y) \in S_{\mathbf{P}}\}$). These at most $3^d$ monochromatic rectangles cover $X \times Y$, whence $C^1(f) \le 3^{\Dhd(f)}$ and $\Dhd(f) \ge (\log_2 C^1(f))/\log_2 3$. Combining this with $\Dhd(f) \ge \frac{1}{2} D(f)$~\cite{hims} and Theorem~\ref{thm:separation} gives
\[
\frac{1}{2} \le \liminf_{D(f) \to \infty} \frac{\Dhd(f)}{D(f)} \le \frac{2}{\log_2 5}
\]
and
\[
0.6309 < \frac{1}{\log_2 3} \le \liminf_{N^1(f) \to \infty} \frac{\Dhd(f)}{N^1(f)} \le \frac{2}{\log_2 5}.
\]
In particular, it remains open whether either lower bound is tight. By Theorem~\ref{thm:upper-fooling}, pushing either $\liminf$ below $1/\log_2(29/12)$ requires lower-bound techniques for $D(f)$ or $N^1(f)$ stronger than fooling sets.
\item Determine the smallest constant $c$ such that every fooling set~$F$ of any function~$f$ satisfies $|F| \le c^{\Dhd(f)}$ (taking $n$-fold direct products $f^{\times n} : X^n \times Y^n \to Z^n$, defined coordinatewise by $f^{\times n}((x^{(1)}, \dots, x^{(n)}),\allowbreak (y^{(1)}, \dots, y^{(n)})) = (f(x^{(1)}, y^{(1)}), \dots,\allowbreak f(x^{(n)}, y^{(n)}))$, shows that allowing an $O(1)$ multiplicative factor does not change~$c$). By Theorems~\ref{thm:separation} and~\ref{thm:upper-fooling}, $c \in [\sqrt{5}, 29/12]$.
\end{enumerate}

\paragraph{AI Disclosure.}
During the preparation of this paper, Claude~Fable~5.2 and Gemini~4~Neon assisted with exploring proof strategies, searching for explicit constructions (including the base function~$f_0$, the vector representation in Lemma~\ref{lem:vectors}, and the optimality certificate in Proposition~\ref{prop:opt}), writing verification scripts, editing, and checking references. The author independently verified all constructions, proofs, and references and takes full responsibility for the content of the paper.

{\small\raggedright

}

\end{document}